\documentclass{jfm}
\usepackage{graphicx}
\usepackage{newtxtext}
\usepackage{newtxmath}
\usepackage{subcaption}
\usepackage{caption}
\usepackage{natbib}
\usepackage{hyperref}
\usepackage[bottom]{footmisc}
\hypersetup{
    colorlinks = true,
    urlcolor   = blue,
    citecolor  = black,
}

\newcommand{\RomanNumeralCaps}[1]

\usepackage[normalem]{ulem}

\title{
Slip-induced instability and transition in viscoelastic channel flow
}

\author{Isaac J. G. Lewis$^{1}$, Miguel Beneitez$^{2}$, C. Ricardo Constante-Amores$^{1}$\corresp{\email{crconsta@illinois.edu} }}

\affiliation{
$^1$Department of Mechanical Science and Engineering, University of Illinois, Urbana Champaign,  USA
\\[\affilskip]
$^2$Department of Mechanical and Aerospace Engineering, The University of Manchester, UK
}

\begin{document}
\maketitle

\begin{abstract}

The addition of a minute concentration of polymers to a Newtonian solvent causes a number of instabilities to occur in rectilinear flows such as the Gorodtsov-Leonov modes, the center mode, and the polymer diffusive instability (PDI).
Here, we examine how velocity-gradient-based Navier slip modifies these instabilities in plane Poiseuille flow for a FENE-P viscoelastic fluid
considering inertialess flow and the finite Reynolds number case using linear stability analysis and direct numerical simulations.
We study a wall-localized mode, termed slip-PDI, which becomes unstable beyond a critical slip length and becomes unstable over an increasingly broad range of Weissenberg numbers and Reynolds numbers as slip increases.
Unlike the conventional PDI, which is enhanced by inertia, the slip-induced unstable region is bounded above in Reynolds number.  
Wall slip is shown to make both the Gorodtsov-Leonov modes and center modes more unstable. 
In the inertialess limit, the nonlinear development of the slip-PDI produces a 
two-dimensional travelling wave that 
becomes unstable to 
spanwise disturbances, leading to a chaotic state that is identified with elastic turbulence. 
At finite Reynolds numbers, the nonlinear evolution of the slip-PDI leads to two-dimensional elasto-inertial turbulence, characterized by the detachment of initially wall-localized polymer-stretch sheets into the channel interior.

\end{abstract}

\section{Introduction}\label{section1}
The addition of a dilute polymer solution to a Newtonian solvent
substantially modifies the behavior of the flow. For high inertia flows, one of the most significant polymeric effects is reduction of drag compared to the Newtonian flow~\citep{Virk1970}. In wall-bounded viscoelastic shear flows, a number of instabilities occur and, under certain conditions, elastic turbulence (ET) and elasto-inertial turbulence (EIT) emerge~\citep{procaccia2008colloquium,samanta2013elasto,arratia2006elastic}.

In many engineering applications, viscoelastic wall-bounded shear flows are not well modeled by the zero-velocity boundary condition at the walls, as many of these surfaces exhibit slip at the microscale. These surfaces can be modeled with a finite Navier slip, which can modify near-wall shear and alter the flow dynamics \citep{LaugaStone2003,MinKim2004,fukagata2006theoretical}. Wall slip has also been shown to exist naturally in cases such as surfactant addition~\citep{Bagheri_slip_2025}, microstructures~\citep{Sundin_Bagheri_2022} and grooved surfaces~\citep{Schonecker2015}.

Several distinct linear instability mechanisms have been identified in rectilinear viscoelastic flows. One family of solutions are the Gorodtsov-Leonov (GL) modes
\citep{gorodtsov1967linear,renardy1986linear}, which were discovered to be the first instability in viscoelastic plane Couette flow (PCF)
and were subsequently shown to persist in plane Poiseuille flow (PPF) \citep{Wilson_1999}.
The centre mode (CM) instability was first reported in viscoelastic pipe flow by \citet{garg2018viscoelastic}, and then identified in  PPF by \citet{khalid2021centre}. \citet{khalid2021continuous} showed that this mode persists to vanishing Reynolds number, establishing a continuous connection between elastic and elasto-inertial instability. Weakly nonlinear analysis by \citet{buza2022weakly} revealed predominantly subcritical behaviour, while \citet{buza2022finite} continued the associated finite-amplitude traveling wave towards the inertialess limit and \cite{morozov2022coherent} carried out direct numerical simulations of the same coherent structure in the inertialess region. More recently, \citet{beneitez2023polymer} discovered the polymer diffusive instability (PDI), a short wavelength wall-localized mode. \citet{Couchman_Beneitez_Page_Kerswell_2024} showed that inertia 
enlarges its unstable parameter range, and increases its growth rate in both PCF and PPF. The nonlinear development of PDI has also been connected to ET and EIT. \citet{beneitez2023polymer} demonstrated that the instability can initiate sustained three-dimensional ET in rectilinear flows. In PPF, \citet{pdi_transition} identified a transition sequence in which a wall-localised travelling wave undergoes secondary instabilities before developing elastic or elasto-inertial chaotic dynamics.

The increase of streamwise wall velocity due to slip boundary conditions causes a reduction in the near-wall velocity gradient.
The wall localization of the GL and PDI modes suggests that this modification of the velocity gradient will have a profound effect on the onset and growth of these modes. Effects of slip on the near-center velocity profile also suggest that the centre mode branch is affected. 
Previous studies, 
however, have largely been restricted to idealized free-slip boundaries or nonlinear, stress-dependent slip laws in the inertialess limit~\citep{graham1995wall,black1996wall,black1999effect,lellep2021purely,Slip_PDI}.
It is important, therefore, to understand whether slip shifts the existing instability mechanisms or whether the instability regions and the most important instability branches are reorganized.

Recent work by \citet{Slip_PDI} investigated the  dynamics of an Oldroyd-B fluid in PPF using a slip condition in which the wall velocity is proportional to the total shear stress, including both viscous and polymer contributions, rather than the velocity gradient considered here. In the inertialess limit,
they identifid four modes of this instability, two of which are antisymmetric (termed PDI-1a and PDI-2a) and two of which are symmetric (PDI-1s and PDI-2s), here we will collectively denote these instabilities as slip-PDI. They also restrict their nonlinear study to inertialess two-dimensional flow. 
Here the velocity-gradient dependent Navier slip is considered to investigate whether this simpler dependence is already capable to deeply affect the stability and transition of the flow.

We go beyond the existing literature by combining linear stability analysis (LSA) and direct numerical simulations of inertial and inertialess FENE-P PPF to investigate how velocity-gradient-based Navier slip modifies the relevant instabilities.
We compute neutral stability curves across the parameter space to examine the effects of slip on relative stability. We then investigate nonlinear development of slip PDI using direct numerical simulations in two and three dimensions, establishing its connection to elastic and elasto-inertial turbulence.
\S \ref{section2} presents the governing equations, the constitutive model used, and the LSA. \S \ref{section3} summarizes the results of LSA as well as two-dimensional and three-dimensional simulations, and final remarks are
presented in \S \ref{section4}.

\section{Governing equations and computational setup}\label{section2}

We consider viscoelastic plane Poiseuille flow in a channel between two infinite plates separated by a height $2h$ in the wall-normal coordinate, $y$ in a channel of length $L_x$ in the streamwise direction, $x$ and width $L_z$ in the spanwise direction, $z$. 
At constant mass flux, the nondimensional governing equations are written for the velocity $\boldsymbol{u}=(u,v,w)$, pressure $p$, and 
polymer conformation tensor $\boldsymbol{C}$.
\begin{subequations}\label{eq:gov}
\begin{align}
\nabla\cdot \boldsymbol{u} =0, \quad \partial_t \boldsymbol{u} + (\boldsymbol{u}\cdot\nabla)\boldsymbol{u} + \nabla p 
&= \frac{\beta}{Re}\,\nabla^2 \boldsymbol{u} 
+ \frac{1-\beta}{Re}\,\nabla\cdot \boldsymbol{T}(\boldsymbol{C}), \label{eq:gov:a} \\[6pt]
\partial_t \boldsymbol{C} + (\boldsymbol{u}\cdot\nabla)\boldsymbol{C} + \boldsymbol{T}(\boldsymbol{C})
&= \boldsymbol{C}\cdot\nabla \boldsymbol{u}
+ (\nabla \boldsymbol{u})^{\mathsf T}\cdot \boldsymbol{C}
+ \varepsilon\,\nabla^2 \boldsymbol{C}, \label{eq:gov:b} 
\end{align}
\end{subequations}

\noindent To close equations \ref{eq:gov:a}-\ref{eq:gov:b}, the FENE--P constitutive model is used to relate $\boldsymbol{T}$ and $\boldsymbol{C}$, where
$\boldsymbol{T}(\boldsymbol{C}) = \big(f(\mathrm{tr}\,\boldsymbol{C})\,\boldsymbol{C} - \boldsymbol{I}\big)/Wi$ with $
f(x) = \left(1 - ({x-3})/{L_{\max}^2}\right)^{-1}$,
where $\boldsymbol{I}$ is the identity tensor and $L_{\max}$ denotes the maximum extensibility of the polymer chains.

The equations are nondimensionalized using the channel half-height $h$ and the constant bulk velocity $U_b=(2h)^{-1}\int_{-h}^{h}u\mathrm{d}y$, which is maintained by adjusting the pressure gradient, giving $Re=\rho U_bh/(\eta_s+\eta_p)$ as the Reynolds number, $Wi=\lambda U_b/h$ as the Weissenberg number, and $\beta=\eta_s/(\eta_s+\eta_p)$ as the viscosity ratio, where $\rho$ and $\lambda$ are the density and polymer relaxation time, respectively.
Unless otherwise stated, all linear stability analysis and integration of \eqref{eq:gov} will be done with $L_{\max}=200$ and $\beta=0.9$.
The term $\varepsilon := (\Rey \text{Sc})^{-1}$ is the polymer diffusivity and $\text{Sc}$ denotes the Schmidt number. Under viscous scaling, the inertialess limit instead gives $\varepsilon=\text{Sc}^{-1}$. In the subsequent work, we will work with $\varepsilon$ directly.

The wall-normal velocity satisfies $v(x,-1,z,t)=v(x,1,z,t)=0$. The streamwise velocity satisfies the Navier-slip conditions 
$u-l_{s}\partial_yu=0$ at $y=-1$ and $u+l_{s}\partial_yu=0$ at $y=1$,
where $l_{s}$ is the slip length normalized by the channel half-height.
We require that $\varepsilon=0$ at $y=\pm1$ such that there is no diffusion of polymer stress. The infinite plates are treated with periodic boundary conditions such that the streamwise and spanwise domains are given by $[0,L_x]$ and $[0,L_z],$ respectively, for domain lengths $L_x,\,L_z.$

We analyse the two-dimensional $(x,y)$ linear stability of the laminar base state by considering infinitesimal perturbations to the laminar profile. 
The linearized equations and their algebraic solution method follow those of \citet{Couchman_Beneitez_Page_Kerswell_2024},
except for the use of Navier-slip boundary conditions, and are therefore omitted here for brevity. 
We seek two-dimensional normal-mode perturbations of the form
$\boldsymbol{q}'(x,y,t)=\hat{\boldsymbol{q}}(y)\exp[ik(x-ct)]$, where $k$ is the streamwise wavenumber and $c=c_r+ic_i$ is the complex wave speed. The resulting eigenvalue problem is discretized using $N$ Chebyshev polynomials,
with $N=400$ unless otherwise stated,
which is sufficient to ensure convergence \citep{beneitez2023polymer}. The temporal growth rate is $kc_i$, with $c_i>0$ indicating linear instability and $c_i=0$ defining neutral stability.

Two-dimensional direct numerical simulations of the governing equations are performed using the spectral framework Dedalus~\citep{2020PhRvR...2b3068B}, as previously done by \citet{buza2022finite,beneitez2023polymer,Morozov_elastic_2023}. In this work, travelling wave solutions, defined as periodic solutions with a constant phase speed and period $T,$ are computed using $[N_x,N_y]=[256,256]$ Fourier and Chebyshev modes in the streamwise and wall-normal directions, respectively, while chaotic cases are solved using $[N_x,N_y]=[800,800]$. All temporal discretization is done using a fixed timestep with the
SBDF3 scheme \citep{Wang2008}. The three-dimensional simulation in this work is solved using $[N_x,N_y,N_z]=[256,256,32].$
To trigger the growth of linear instabilities in the DNS for the two-dimensional case, we take initial conditions of the form
$\boldsymbol{u}(x,y,0)=\left(U(y)+\hat{u}(y)e^{ikx}\right)\boldsymbol{e}_x+\hat{v}(y)e^{ikx}\boldsymbol{e}_y$,
where $\hat{u}(y),\hat{v}(y)$ are the components of an eigenfunction determined from the LSA and $\boldsymbol{e}_x,\boldsymbol{e}_y$ are the standard basis vectors.

\section{Results}\label{section3}

\subsection{Linear stability and reorganization of unstable modes}

\begin{figure}
\centering
\includegraphics[width=0.83\linewidth]{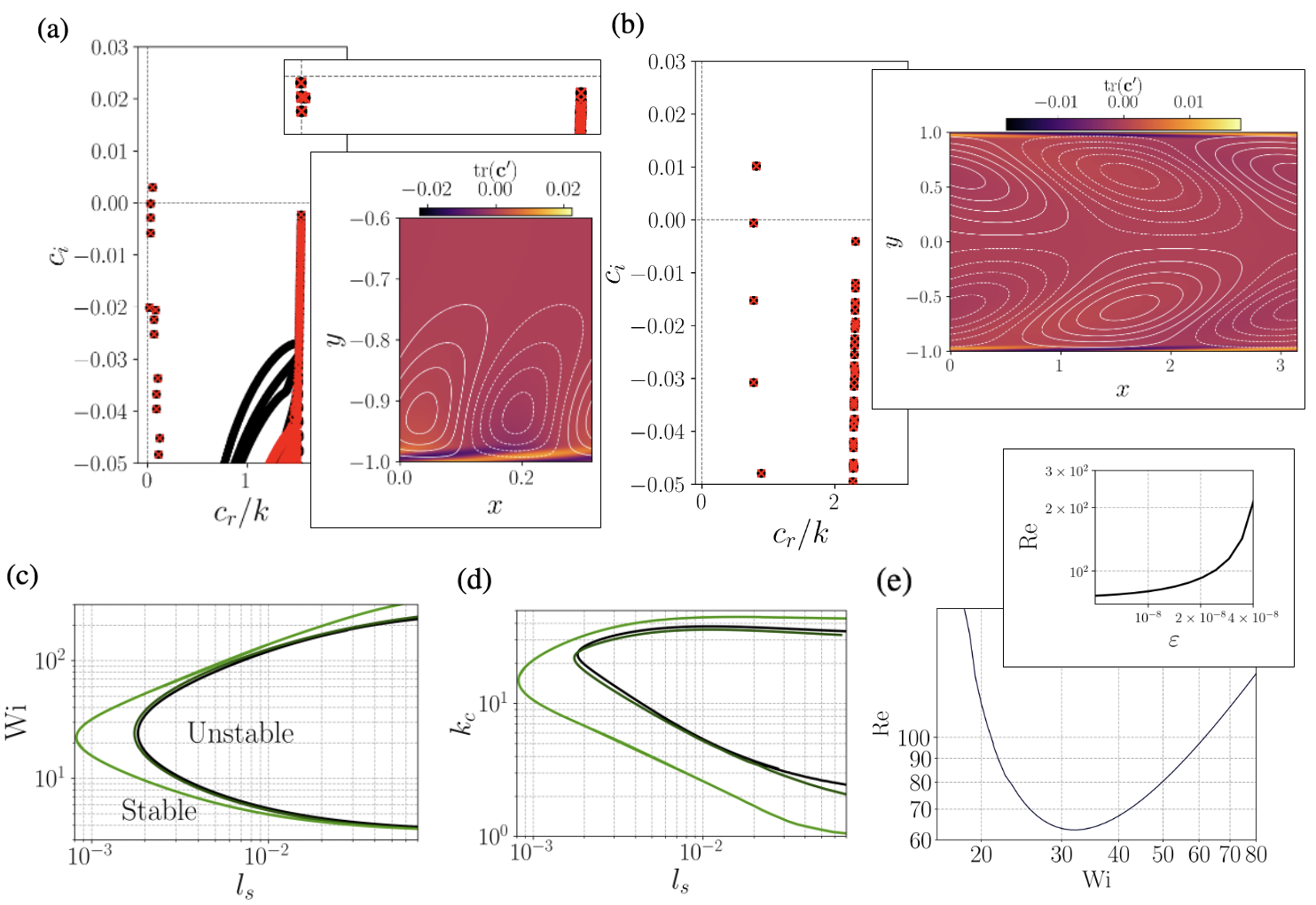}
\caption{Linear instabilities and neutral curves of PPF with Navier slip.
(a) Eigenvalue spectra of the slip-PDI at $\mathrm{Re}=100,\,\mathrm{Wi}=20,\,l_s=0.01,\,k=6,\,\varepsilon=10^{-5}$ with $N=400$ (black circles) and $N=500$ (red crosses).
Upper inset: leading eigenvalues at $l_s=0$, with all other parameters unchanged.
Lower inset: eigenfunction ($-1\leq y\leq-0.5$): colour denotes $\operatorname{tr}(\boldsymbol{C}')$, with positive (solid) and negative (dotted) streamlines.
(b) Eigenvalue spectrum of the GL mode for $\text{Re}=25,$ $\text{Wi}=50$, $l_s=0.25$ with $k=2.$ Inset: most unstable eigenfunction.
(c) Neutral curves of slip-PDI in the $\text{Wi}-l_s$ plane for $\text{Re}=[2,10,100$, $1000$] (dark to light green)
with $\varepsilon=10^{-5}$ and $L_{\max}=200$. 
(d) Corresponding critical wavenumber $k_c$ versus $l_s$.
(e) Neutral curve of the GL instability in the $(\mathrm{Wi},\mathrm{Re})$ plane at $l_s=0.15$ and $\varepsilon=10^{-8}$. Inset: continuation of  $\mathrm{Re}_c$ with polymer diffusivity $\varepsilon$.}
\label{fig:pdi-efun}
\end{figure}

\begin{figure}
\centering
\includegraphics[width=0.85\linewidth]{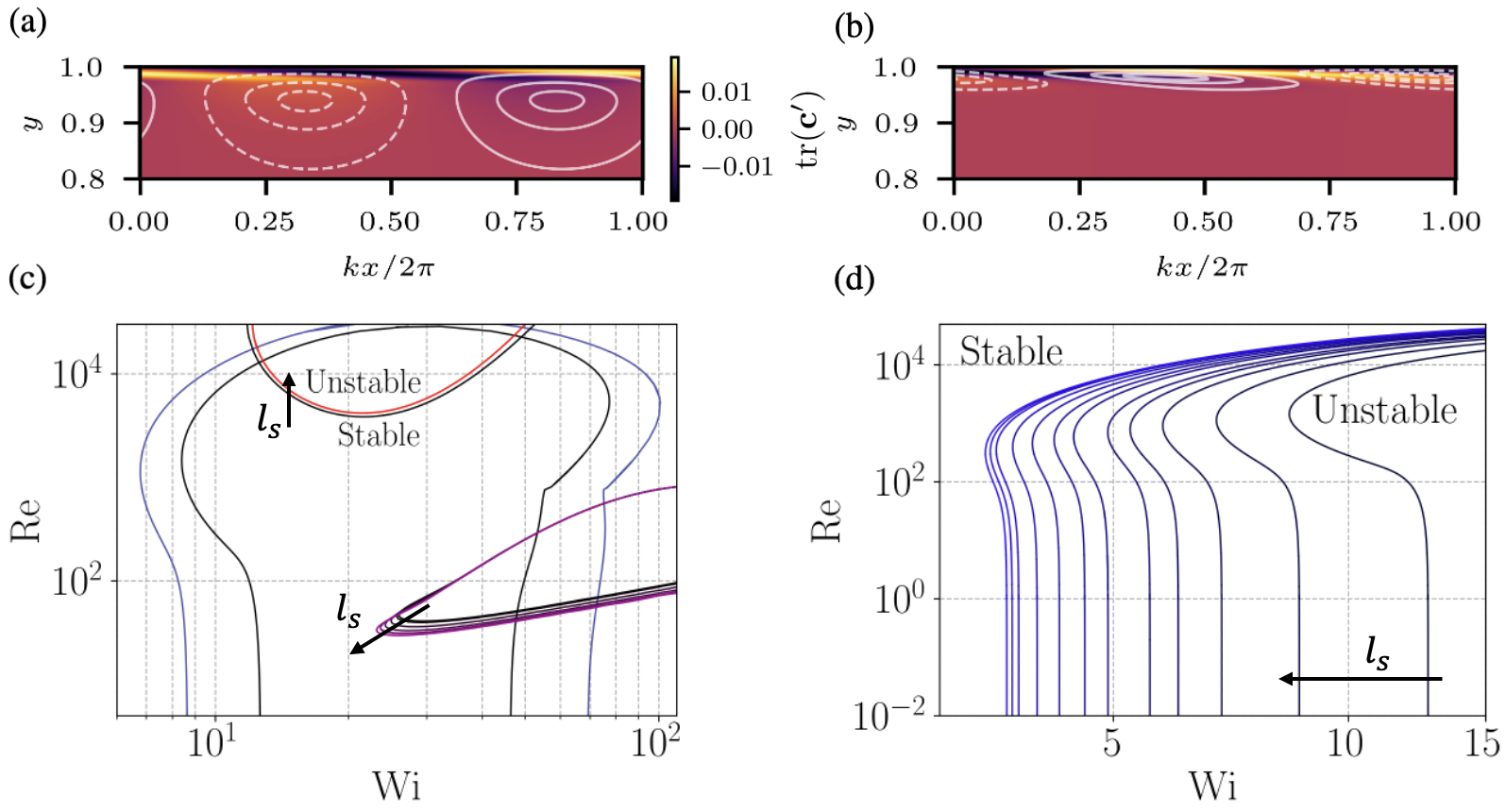}
\includegraphics[width=0.8\linewidth]{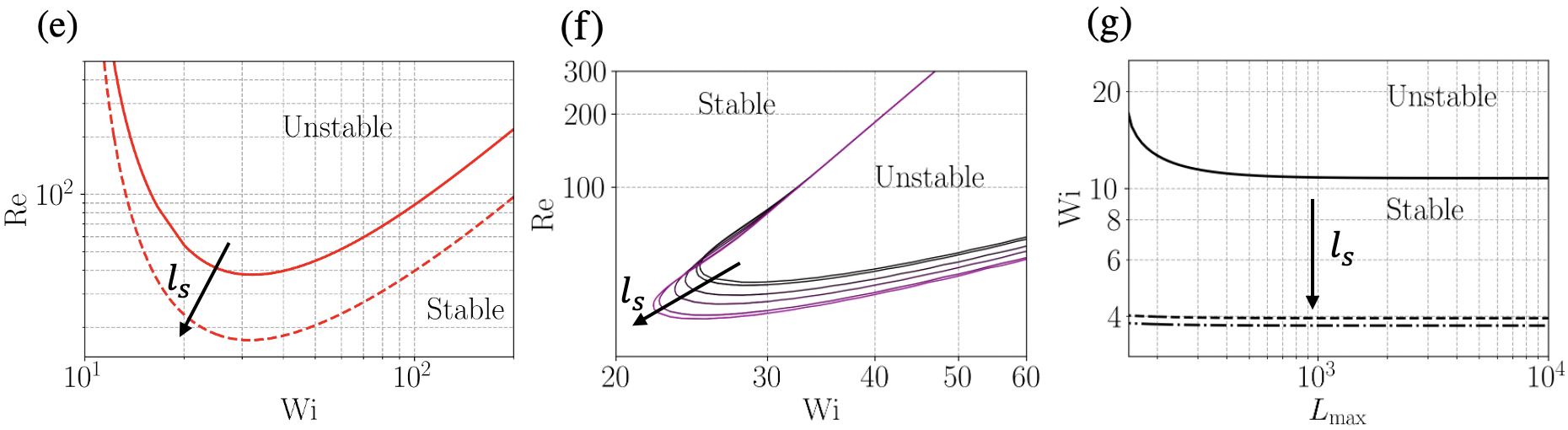}
\caption{
Effect of wall slip on neutral stability boundaries of PPF. (a) Most unstable eigenfunction for $\mathrm{Re}=0,\,\mathrm{Wi}=10,\,l_s=0.1,\, k=20$ (b) Most unstable eigenfunction for $\mathrm{Re}=10000,\,\mathrm{Wi}=10,\,l_s=0.1,\, k=55.6$
(c)  Neutral curves in the $(\mathrm{Wi},\mathrm{Re})$ plane for PDI, centre mode and slip-PDI in a FENE-P fluid with $\varepsilon=10^{-5}$ and $L_{\max}=200$. The PDI curves correspond to $l_s=0$ (black) and $10^{-6}$ (red). The slip-PDI curves correspond $l_s=0.0025$ and $0.004$.
(d) Branch of the slip-PDI in panel (c) for slip lengths
$l_s=0.0025,$ $ 0.004,$ $ 0.006, $ $0.008, $ $0.01, $ $0.015, $ $0.02, 0.03, $ $0.05, $ $0.1, $ $0.15,$ and $0.25$, 
from dark to light color, respectively. 
(e) 
Neutral curves of GL modes in an Oldroyd-B fluid with $\varepsilon=0$ at $l_s=0.15$ (solid line) and $l_s=0.25$ (dashed line).
(f) Neutral curves of the center mode instability in an Oldroyd-B fluid with $\varepsilon=0$ for $l_s=0, 0.01,0.05,0.1,0.15,0.2,$ and $0.25$, respectively, from dark color to light color. 
(g) Dependence of critical \text{Wi} of the slip-PDI with $L_{\max}$ for $l_s=0.0025$ (solid), $0.05$ (dashed), and $0.1$ (dash dotted).
\label{LSA_fig2} }
\end{figure}

Figure~\ref{fig:pdi-efun}a compares the spectra obtained at $\text{Re}=100$, $\text{Wi}=20$, $l_s=0.01,$ $k=6,$ $\varepsilon=10^{-5}$ with $N=400$ and $500$, showing convergence of the eigenvalues through filtering of the continuous spectrum, as done in \citet{Wilson_1999}. 
In this case, the unstable eigenvalues lie close to zero phase speed, with the leading mode having a growth rate of $c_i = 0.02584 $, 
whose eigenfunction is confined to a thin layer adjacent to the wall.
Within this layer, counter-rotating vortices are accompanied by sheets of polymer stress.
This near-wall structure closely resembles the PDI identified by \citet{beneitez2023polymer}.
Furthermore, varying the polymer diffusivity $\epsilon$ yields $k_c\propto\epsilon^{-1/2}$ (not shown), consistent with the characteristic PDI scaling. 
Continuing this mode in $l_s$ shows that the instability region does not reach $l_s=0$ as shown in the upper right inset. Hence,
we identify
this mode as a slip-induced PDI (hereafter slip-PDI) in agreement with the recent results reported by \citet{Slip_PDI}. 
For higher inertia and $\varepsilon=0$, where PDI is not present, GL modes are observed, as shown in figure~\ref{fig:pdi-efun}b and the inset for $\mathrm{Re}=25$, $\mathrm{Wi}=50$, $l_s=0.25$ and $k=2$. As shown in the inset, these are characterized by structures which span the further into the channel. However these modes appear to 
become stable for polymer diffusivity values greater than $\varepsilon=\mathcal{O}(10^{-7})$ as shown in the inset of Figure~\ref{fig:pdi-efun}e.  
The instability can therefore be distinguished from the slip-PDI due to its stabilization with increasing $\varepsilon$ and existence at $\varepsilon=0,$.

We now present the neutral stability curves 
in the parameter space $(Re,Wi,l_s,\varepsilon)$.
Figure \ref{fig:pdi-efun}c shows neutral curves of the slip-PDI in the $(l_s,\mathrm{Wi})$ plane for $\mathrm{Re}=[2,10,100,1000]$,
with $\varepsilon=10^{-5}$ and $L_{\max}=200$.
For $\mathrm{Re}=2$--$100$, the curves nearly collapse, with a critical slip length $l_{s,c}\simeq1.8\times10^{-3}$ at $\mathrm{Wi}\simeq20$--$25$.
Increasing $l_s$ beyond $l_{s,c}$ extends the unstable region toward widening ranges of $\mathrm{Wi}.$
Below the critical slip length, the instability landscape is mainly unchanged from the no-slip case.
At $\mathrm{Re}=1000$, the minimum slip length decreases to approximately $8\times10^{-4}$, while $\mathrm{Wi}_c\approx22$ corresponding to this minimum remains nearly unchanged. Thus, inertia has a relatively weak influence on the onset of slip-PDI up to $\mathrm{Re}=100$, but appreciably lowers the slip threshold at $\mathrm{Re}=1000$. (We will discuss in more detail the dependence on $\mathrm{Re}$ below for Figure~\ref{LSA_fig2}c).

The critical wavenumbers $k_c$ along these neutral curves are shown in figure \ref{fig:pdi-efun}d.
The high $\mathrm{Wi}$ branch in figure~\ref{fig:pdi-efun}c corresponds to the low $k_c$ branch in figure~\ref{fig:pdi-efun}d and vice-versa.
This difference suggests that the mechanisms setting the lower and upper stability limits are different. 
Inertia further shifts the upper branch of the instability towards shorter scale (larger $k$) modes, most noticeably at $\mathrm{Re}=1000$. For $\varepsilon\gtrsim10^{-5},$ similar behavior occurs for the inertial PDI mode in \citet{Couchman_Beneitez_Page_Kerswell_2024} where the critical wavenumber for $\mathrm{Re}=1000$ is about an order of magnitude higher than for the inertialess case.

Finally, figure~\ref{fig:pdi-efun}e shows 
a GL mode neutral curve
at $l_s=0.15$ in the $\text{Re}-\text{Wi}$ plane at $\varepsilon=10^{-8}$. 
The minimum Reynolds number for instability is nonzero, indicating an elasto-inertial nature in contrast to the slip-PDI, which persists in the inertialess limit as discussed below in Figure~\ref{LSA_fig2}c.
The inset shows the continuation of the GL neutral stability threshold with increasing polymer diffusivity $\varepsilon$.

Two examples of eigenfunctions of the slip PDI are shown in Figure~\ref{LSA_fig2}a-b for the cases $\mathrm{Re}=0$, $k=20$ and $\mathrm{Re}=10000$, $k=55.6,$ respectively, with $\mathrm{Wi}=10,\,l_s=0.1$. The shapes of the polymer stretch sheets are nearly identical between the two. 
The streamlines for the inertial eigenfunction are only in the range $y=0.95-1,$ indicating that the eigenfunctions are strongly affected by the importance of near-wall shear stress. Figure~\ref{LSA_fig2}(c) shows the neutral stability boundaries in the $(\mathrm{Wi},\mathrm{Re})$ plane,  
illustrating how wall slip modifies the previously identified instability branches of PPF. For LSA, we fix the polymer diffusivity at $\varepsilon=10^{-5}$, as in \citet{Couchman_Beneitez_Page_Kerswell_2024}, to compare results with their inertial PDI. At this diffusivity, the GL instability is suppressed 
over the Reynolds number range considered (see figure \ref{fig:pdi-efun}e), allowing the effects of slip on other instability branches to be examined separately. 

The distinction between slip-PDI and the non-slip PDI becomes clearer in figure~\ref{LSA_fig2}(c). Increasing $l_s$ reduces the critical $\mathrm{Wi}$ for the slip-PDI, while the unstable region remains bounded above in $\mathrm{Re}$. As $\mathrm{Re}\to0$, the neutral curves approach finite, slip-dependent values of $\mathrm{Wi}$, confirming that inertia is not required for instability (in agreement with \citet{beneitez2023polymer}). In contrast to the non-slip PDI studied by \citet{Couchman_Beneitez_Page_Kerswell_2024}, which is enhanced by inertia, slip-PDI is restabilized at sufficiently large $\mathrm{Re}$. 
Despite the diffusive nature and scaling similarity between slip-PDI and the non-slip PDI, slip-PDI ceases to exist above a critical value of $\mathrm{Re}$ while PDI is bounded below in $\mathrm{Re}.$ 
For the non-slip PDI, introduction of a very small amount of slip also increases the critical value of $\mathrm{Re}.$ 
Re-independent behavior of critical values of $\mathrm{Re}$ and $\mathrm{Wi}$ with respect to $l_s$ are shown in figure~\ref{LSA_fig2}d for $l_s$ between 0.0025 and $0.25.$

Wall slip also destabilizes the GL modes, reducing their minimum unstable Reynolds number as $l_s$ increases from $0.15$ to $0.25$ (figure~\ref{LSA_fig2}e). By contrast, the centre mode neutral curves remain comparatively insensitive to slip (figure~\ref{LSA_fig2}f), consistent with the 
central
localization of this instability. 
Finally, figure~\ref{LSA_fig2}g shows that $\mathrm{Wi}_c$ of the slip-PDI approaches a finite, slip-dependent value as $L_{\max}$ increases, indicating that finite polymer extensibility is not necessary for its onset and has much less influence than for inertial PDI \citep{beneitez2023polymer}.

\subsection{Nonlinear evolution and transition to chaotic dynamics}

\begin{figure}
\centering
\includegraphics[width=0.8\linewidth]{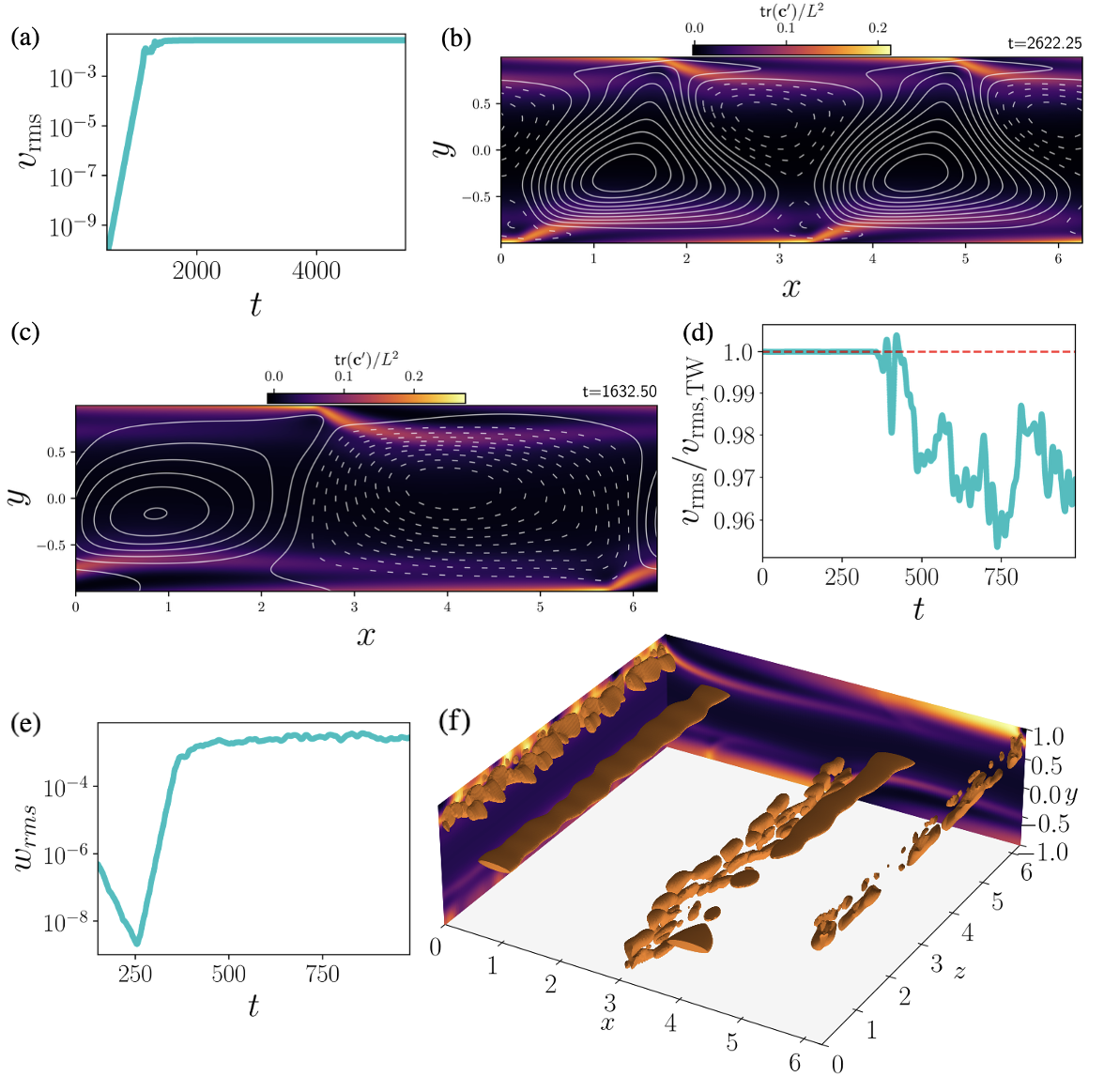}
\caption{
DNS at $\text{Re}=0$.
(a)  Time evolution of $v_{\mathrm{rms}}$ at  $\text{Wi}=10,$ $l_s=0.1$ and $\varepsilon=5\times10^{-4}$, which correspond to the nonlinear traveling wave pictured in (b). In the snapshot,  the color is $\mathrm{tr}(\mathbf{c}')$, and the solid and dashed lines are positive and negative perturbation streamlines. (c) Snapshot of the converged traveling wave used in 3D simulations. (d) Variation of $v_{\text{rms}}$ for the 3D simulation (cyan points) in (f). Red dotted line is the steady value of $v_{\mathrm{rms},\mathrm{TW}}$ (e) Variation of spanwise RMS velocity $w_{\mathrm{rms}}$ for the 3D simulation. (f) Snapshot of the 3D flow following destabilisation of the travelling wave. Orange isosurfaces denote $0.05Q_{\max}$
with $Q_{\max}$ taken from the 2D travelling wave.
Colour plots are $\mathrm{tr}(\mathbf{c}')$ at corresponding planes.}\label{fig:Re0Wi10}

\end{figure}

\begin{figure}
\centering
\includegraphics[width=0.8\linewidth]{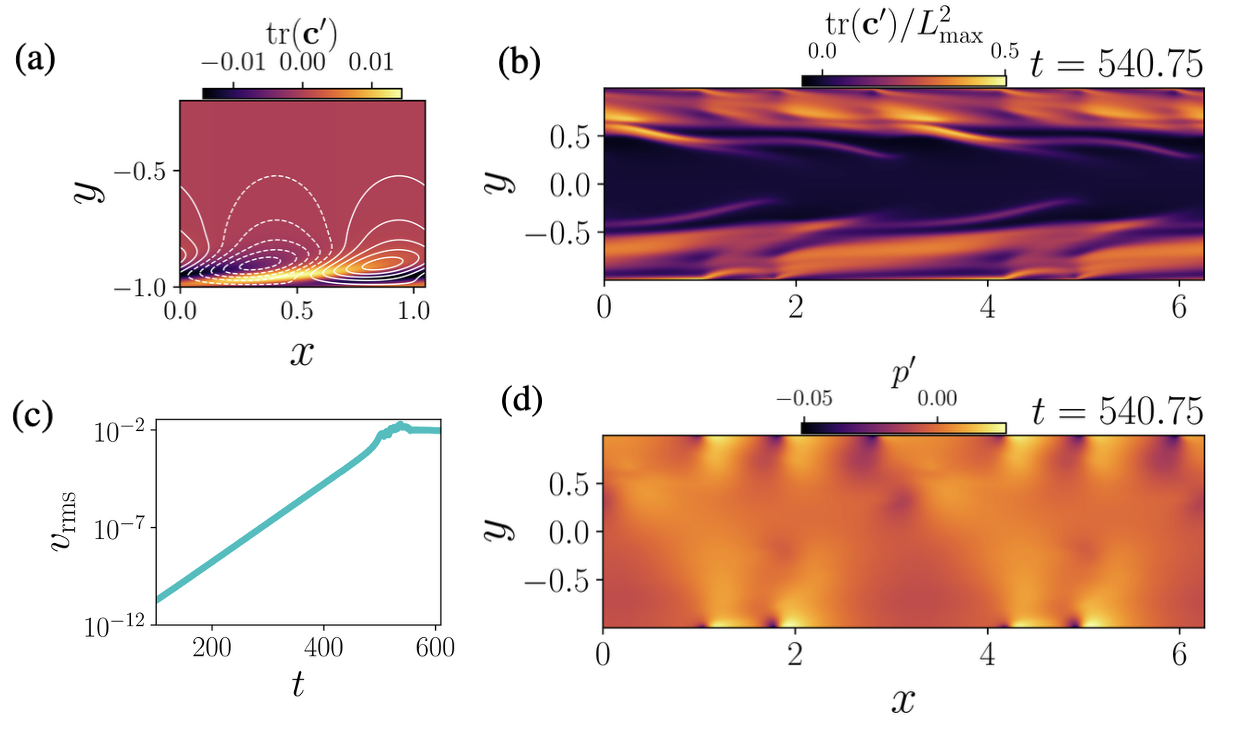}
\caption{DNS at $\text{Re}=1000,$ $\text{Wi}=20$, $l_s=0.05$ and $\varepsilon=10^{-4}$, initialized by perturbing the laminar flow with the most unstable eigenfunction with a wall-normal velocity amplitude of $10^{-11}$. (a) Most unstable eigenfunction from solution of LSA at $k=6.$ (b) Snapshot of the DNS at $t=540.75$, with color indicating $\text{tr}(\mathbf{c}')/L_{\max}^2$. %
(c) Perturbation pressure at the instant shown in panel (b).}\label{fig:Re1000Wi60}
\end{figure}

The DNS and stability results are shown to agree through the wall mode eigenfunction at $l_s=0.01$, $\Rey=0$, $Wi=50$, $\beta=0.9$, $L_{\max}=200$, $\varepsilon=10^{-4}$ and $k=5$. Initialized accordingly with amplitude $A=10^{-8}$, the perturbation grows exponentially at the rate predicted by the eigenvalue $c_r+\mathrm{i}c_i=0.09379+0.005989\mathrm{i}$ with an error of $0.5\%.$
As has been shown above, the slip-PDI is the dominant instability mechanism for a large range of $\mathrm{Re}$ and $\mathrm{Wi}.$ Due to this, and the lack of study of the development of this instability, we focus only on the slip-PDI, and proceed to examine its nonlinear evolution using DNS at $\text{Re}=0,$ $\text{Wi}=10$ and $l_s=0.1$, 
shown in Figure~\ref{fig:Re0Wi10}.
We perturb the laminar base flow by a projection of the most unstable eigenfunction 
at $k=6$ onto the flow with amplitude $10^{-11}$. 
The disturbance initially grows exponentially before saturating into a two-dimensional travelling wave, as indicated by the evolution of  $v_{\text{rms}}$ in figure~\ref{fig:Re0Wi10}a. During nonlinear saturation, the initially short-wavelength structures merge into larger structures and polymer-stretch sheets of a length scale comparable to the channel height.
Figure~\ref{fig:Re0Wi10}(b) shows the resulting travelling wave at $\varepsilon=5\times10^{-4}$ where the color represents the normalized perturbation trace, $\text{tr}(\mathbf{c}')/L_{\max}^2$, where $\mathbf{c}'$ is defined as the conformation tensor subtracted by the laminar conformation tensor. The solid and dashed contour lines represent positive and negative perturbation streamlines, respectively, which are computed by taking the levels sets of the streamfunction subtracted by the laminar streamfunction.

Figure~\ref{fig:Re0Wi10}c shows a saturated traveling wave
with half the wavenumber of that in panel \ref{fig:Re0Wi10}b,  obtained by nonlinear continuation from $\varepsilon=10^{-3}$ with all other parameters fixed. The streamwise power spectrum of both of these traveling waves confirms that the dominant wavenumber of Figure~\ref{fig:Re0Wi10}c is one and of Figure~\ref{fig:Re0Wi10}b is two. The phase speeds were then verified to be $c/U_b=0.48596$ for the solution in Figure~\ref{fig:Re0Wi10}c and $c/U_b=0.47124$ for Figure~\ref{fig:Re0Wi10}b.  These results demonstrate the coexistence of (at least) two attracting travelling waves at the same parameters.
We note that similar traveling wave states are observed for simulations where the slip-PDI mode is unstable at $\mathrm{Re}=0$, varied between slip lengths $l_s=0.01$ and $0.25$ as well as between $\text{Wi}=10$ and $50$ and $\varepsilon=10^{-3}$ and $10^{-5}.$ Very similar structures in the perturbation velocities appear focused around the centerline of the channel as well as similar antisymmetric polymer stress sheets. In \citet{Slip_PDI}, the saturated traveling wave is only shown to exist for $\mathrm{Re}=0,\,\mathrm{Wi}=18,\,b=0.01,\,\varepsilon=10^{-4},$ where $b$ is given by $u=\pm b(\beta\partial u/\partial y+(1-\beta)T_{xy})$ at $y=\pm1$, and $T_{xy}$ is the shear component of polymer stress.

We now investigate 
the stability of this nonlinear state to three-dimensional disturbances. The traveling wave is extruded in 
$z$ with 
$L_z=2\pi$ and perturbed with randomly sampled spanwise noise of amplitude $10^{-5}.$ Figure \ref{fig:Re0Wi10}d shows the subsequent
time evolution of $v_{\text{rms}}$, normalised by the average value of the two-dimensional travelling wave. Note that in this figure, and in all following figures of $v_{\mathrm{rms}}$ we have removed the initial part of the time series for visualization purposes.
Following an initial developing region, the flow departs from the traveling wave along unstable modes, leading to a chaotic state (see time interval $t\sim400-600).$
Thus, we observe the transition to a temporally aperiodic state, which we identify as elastic turbulence \citep{FoggiRota2024}.
The resulting 3D
chaotic state is shown in Figure~\ref{fig:Re0Wi10}f at $t=832.75$, where the color plot at $z=2\pi$ is $\text{tr}(\mathbf{c}')(x,y,2\pi)$,
at $x=0$ is $\text{tr}(\mathbf{c}')(0,y,z)$,
and the orange
isosurfaces are of $Q=0.05Q_{\max}$, where
$Q_{\max}$ is the maximum value of the
$Q$-criterion, \citep{Jeong_Hussain_1995},
highlighting vortical structures
present in the flow.
The figure shows that the vortical structures are concentrated in distinct streamwise regions, where larger coherent structures coexist with smaller, fragmented vortices. Comparison with the 2D travelling wave in figure \ref{fig:Re0Wi10}b suggests that the 3D dynamics remain organised by the large-scale structures established during nonlinear saturation with spanwise modulation.
The polymer-stretch field retains narrow regions of enhanced stretching adjacent to the walls, resembling the sheets present in the 2D travelling wave. 
This behavior suggests that the spanwise stability of inertialess polymer diffusive modes (PDI and slip-PDI) is consistent in wall-bounded shear flows (PPF and PCF).
We give in Figure~\ref{fig:Re0Wi10}e the spanwise RMS velocity $w_{\mathrm{rms}}$ confirming an exponentially growing mode with growth rate $\sim$ 0.1154
. After approximately 450 time units the value of $w_{\text{rms}}$ becomes statistically stationary, indicating saturation of a chaotic state.

We finally show the nonlinear development of the slip-PDI mode at finite inertia for
$\text{Re}=1000,$ $\text{Wi}=20,$ $l_s=0.05$ and $\varepsilon=10^{-4}$ (see figure \ref{fig:Re1000Wi60}).
This simulation was initialized by taking a perturbation with a projection of the most unstable eigenfunction at 
$k=6$ (shown in figure \ref{fig:Re1000Wi60}a), with an initial velocity amplitude of $10^{-11}$.
Similar to the simulation in figure~\ref{fig:Re0Wi10}, the eigenfunction grows and becomes nonlinearly modulated, which is shown by the variation of $v_{\mathrm{rms}}$ in figure~\ref{fig:Re1000Wi60}c.
The resulting nonlinear flow exhibits thin, inclined sheets of enhanced polymer stretch concentrated predominantly near the walls (figure~\ref{fig:Re1000Wi60}b). Although the linear slip-PDI eigenfunction is strongly confined to the wall, the nonlinear state contains polymer stretch structures extending towards the channel centre, which are considerably shorter and less regularly organised than those of the inertialess travelling wave in Figure~\ref{fig:Re0Wi10}b,c. The accompanying pressure perturbations (figure \ref{fig:Re1000Wi60}d) show nearly pointwise concentrations at the loci of the polymer stretch sheets. These inclined polymer stretch sheets 
are characteristic of structures reported in EIT \citep{samanta2013elasto,Dubief_2018}, providing evidence that at finite $\mathrm{Re}$ slip-PDI provides a route to EIT.
This solution appears to have a symmetry with wavenumber approximately $k=2$, as can be seen in the perturbation pressure snapshot in Figure~\ref{fig:Re1000Wi60}d. In contrast to the inertialess case, where the instability 
saturates into a 
travelling wave, the finite inertia flow develops into disordered polymer sheets.

\section{Conclusions}\label{section4}
In this work, we have investigated the influence of Navier wall slip on the known linear instabilities and transition to nonlinear dynamics of viscoelastic 
PPF
in the inertial and inertialess regimes. 
We have identified a wall-localized instability, 
the slip-PDI, which exhibits both the characteristic scaling $k_c\propto\varepsilon^{-1/2}$ and the eigenfunction structure of the previously reported diffusive instabilities, but exists even when the non-slip PDI requires inertia.
Through an examination of neutral curves, we have outlined the effects of wall slip on the centre mode, Gorodtsov--Leonov modes and PDI. The slip-PDI emerges beyond a critical slip length of $l_{s,c}\approx8\times10^{-4}$ and can become the dominant linear instability over a broad range of parameters. In contrast, the CM is only weakly affected by wall slip, while the elasto-inertial GL-mode instability is restricted to finite Reynolds numbers and is 
suppressed by values of diffusion as low as $\varepsilon\sim \mathcal{O}(10^{-7})$. The slip-PDI was also shown to only exist below a critical Re in contrast to non-slip PDI which is bounded from below in Re.

In the inertialess case, nonlinear evolution of the slip-PDI experiences nonlinear saturation into a two-dimensional, antisymmetric traveling wave.
This state was shown to be unstable to spanwise perturbations, whose development results in structures which correspond with elastic turbulence \citep{Garg_2026,FoggiRota2024}.
At sufficiently large Reynolds numbers, the nonlinear evolution of the slip-PDI leads to a chaotic state characteristic of two-dimensional EIT, accompanied by the detachment of the initially wall-localized sheets of polymer stretch into the channel interior.
Hence our results establish two routes from instabilities in slip flow to chaotic dynamics,
namely EIT in two dimensions at finite Reynolds numbers, and ET in three dimensions in the absence of inertia. The results have consequences for flows pertaining to many natural and engineered surfaces, and the effects of slip over these surfaces for viscoelastic flows should be further studied computationally and experimentally.\\

\bibliographystyle{jfm}
\bibliography{jfm}

\end{document}